\documentclass[11pt,a4paper,twocolumn]{article}
\usepackage[T1]{fontenc}
\usepackage[top=21mm,bottom=24mm,left=20mm,right=20mm,footskip=11mm]{geometry}
\usepackage{amsmath,amsthm}
\usepackage{lmodern}
\usepackage{tgtermes,newtxmath}
\usepackage{bm,booktabs,array,cite}
\usepackage{microtype}
\usepackage{enumitem}
\usepackage{titlesec}
\usepackage{caption}
\usepackage{flushend}
\usepackage[hidelinks]{hyperref}

\titleformat{\section}{\raggedright\large\bfseries}{\thesection}{0.6em}{}
\titleformat{\subsection}{\raggedright\normalsize\bfseries}{\thesubsection}{0.55em}{}
\titlespacing*{\section}{0pt}{13pt plus 3pt minus 2pt}{6pt plus 1pt}
\titlespacing*{\subsection}{0pt}{10pt plus 2pt minus 2pt}{4pt plus 1pt}
\setlist[enumerate]{itemsep=1pt,parsep=0pt,topsep=4pt,leftmargin=*}
\setlist[itemize]{itemsep=1pt,parsep=0pt,topsep=4pt,leftmargin=*}
\setlist[description]{itemsep=1pt,parsep=0pt,topsep=4pt,leftmargin=1.7em}
\AtBeginDocument{%
  \setlength{\abovedisplayskip}{8pt plus 2pt minus 2pt}%
  \setlength{\belowdisplayskip}{8pt plus 2pt minus 2pt}%
  \setlength{\abovedisplayshortskip}{3pt plus 1pt}%
  \setlength{\belowdisplayshortskip}{4pt plus 2pt minus 1pt}%
}

\newtheorem{proposition}{Proposition}

\newcommand{\doi}[1]{%
\href{https://doi.org/#1}{\nolinkurl{#1}}}

\newcommand{\email}[1]{%
\href{mailto:#1}{\textnormal{#1}}}

\newcommand{\norm}[1]{\left\lVert #1\right\rVert}
\newcommand{\trans}{^{\mathsf T}}
\newcommand{\herm}{^{\mathsf H}}
\newcommand{\jj}{\mathrm{j}}

\hypersetup{
pdftitle={
A Fast Multiport Parasitic Extraction Method
for Printed Circuit Boards in Power Converters
},
pdfauthor={
Ran Ou, Huan Chen, Bowen Su,
Zengyang Liu, Jiahua Ying, Kai Sun
},
pdfsubject={
Electromagnetic model order reduction and
PCB parasitic extraction
},
pdfkeywords={
Power electronics,
printed circuit boards,
parasitic extraction,
model order reduction,
PEEC
}
}

\title{A Fast Multiport Parasitic Extraction Method\\
for Printed Circuit Boards in Power Converters}
\author{Ran Ou, Huan Chen, Bowen Su, Zengyang Liu, Jiahua Ying, and Kai Sun}
\date{}

\makeatletter
\renewcommand{\maketitle}{%
  \begingroup\centering
  {\LARGE\bfseries\@title\par}
  \vspace{6pt}
  {\large\@author\textsuperscript{*}\par}
  \vspace{4pt}
  {\small Department of Electrical Engineering,\\
   State Key Laboratory of Power System Operation and Control, Tsinghua University, China\par}
  \vspace{3pt}
  {\footnotesize
    \email{or22@mails.tsinghua.edu.cn}\quad
    \email{chenh18@tsinghua.org.cn}\quad
    \email{subw24@mails.tsinghua.edu.cn}\\[1pt]
    \email{liuzy23@mails.tsinghua.edu.cn}\quad
    \email{yingjh21@mails.tsinghua.edu.cn}\quad
    \textsuperscript{*}\email{sun-kai@mail.tsinghua.edu.cn}\ (corresponding author)\par}
  \endgroup
  \vspace{11pt}}
\makeatother

\renewenvironment{abstract}
  {\small\setlength{\parindent}{0pt}\setlength{\parskip}{3pt}%
   \noindent\textbf{Abstract.}\enspace\ignorespaces}
  {\par\vspace{4pt}}

\begin{document}

\twocolumn[%
\begin{minipage}{\textwidth}
\maketitle
\begin{abstract}
We develop a fast and accurate method to extract multiport resistance ($R$) and inductance ($L$) matrices for power
converter printed circuit boards (PCBs). An eight-frequency $R$ and $L$ sweep from DC to 100~kHz
took under 1~s for eight of nine configurations. These eight had 3,217--7,914 conductor elements
and 34--65 ports.
Three techniques accelerate extraction. First, we assemble one excitation
per port before reduction, using area weights for uniform current density.
Second, resistance-weighted projection separates exact discrete DC currents
from frequency-dependent redistribution. Third, a residual bound
guides refinement of a shared Ritz basis.

We used seven configurations to develop the model, and the median speedup over FastHenry Arnoldi was $23.69\times$.
Runs on the two held-out boards
gave $886.36\times$ and $2031.29\times$.
Across all nine configurations, peak relative Frobenius discrepancies
against FastHenry were 2.19\% for $R$ and 3.94\% for $L$. Without retuning, we applied
the solver to 136 DC-link capacitor busbar layouts at 0.2--1.2~MHz.
The median peak discrepancies relative to full-order PEEC were 3.53\% for $R$
and 0.70\% for $L$, with all $L$ discrepancies below 0.89\%.
Median extraction times per layout were
4.94~s for our solver and 44.88~s for
PEEC, and the median per-layout speedup was $10.49\times$.
\end{abstract}
{\small\noindent\textbf{Keywords.}\enspace
Power electronics, printed circuit boards, parasitic extraction, model order reduction,
partial element equivalent circuit, multiport impedance, electromagnetic simulation.\par}
\vspace{9pt}
\end{minipage}]

\section{Introduction}

AI-assisted design of printed circuit boards (PCBs) for power
converters requires fast, quantitative feedback on each candidate
layout. For example, a reinforcement learning reward can penalize
high switching-loop inductance. Other optimizers can rank layouts
by the same metric. 

Three-dimensional finite element simulations offer high numerical
accuracy, but the fine meshes needed to resolve copper layers, vias
and narrow gaps make repeated simulations costly.
For a complex board, the simulation could take tens or even hundreds of hours.

Specialized solvers accelerate extraction while maintaining high
accuracy. FastHenry computes resistance and inductance, and
FasterCap computes capacitance \cite{fiesser2021,kamon1994}.
However, running a full multiport sweep for every candidate can still be
impractical. Even with Arnoldi model reduction \cite{silveira1996}, FastHenry took
over 20~min to extract the $R$ and $L$ matrices
of the 151-port DCDC LLC board at eight frequencies (Table~\ref{tab:runtime}).

We aim to speed up evaluation of all the important ports like switching, gate-drive, decoupling
and sensing paths while retaining all
mutual couplings. The resulting matrices support further optimizations of the design 
both by human engineers and through automation methods.

Our contributions can be summarized as follows:

\begingroup
\linespread{1.14}\small
\begin{enumerate}[itemsep=4pt]
\item \textbf{Multiport model reduction.}
We assemble one excitation per requested port
before reduction, accounting for the
contact boundary conditions.
We then combine resistance-weighted projection,
which isolates the exact discrete DC solution,
with a shared Ritz basis for current redistribution.
A residual bound guides basis refinement across
frequencies.

\item \textbf{Power converter PCBs.}
The nine test configurations include buck, boost,
buck--boost, flyback and LLC resonant converters, a solar charge
controller with maximum power point tracking and a SiC totem-pole
rectifier with power factor correction. Thus showing our method's generality and independence of topology types.

\item \textbf{Speed and accuracy.}
Across all nine PCB configurations, the speedup over
FastHenry Arnoldi averaged $363.12\times$, with a median
of $37.16\times$. The median peak relative Frobenius
discrepancies were 0.61\% for $R$ and 2.12\% for $L$.

\item \textbf{Potential applications.}
These
extracted matrices could help designers
rank layouts. With this speed, it can serve as a penalty in reinforcement learning or help with other design automation cases.
\end{enumerate}
\endgroup

% ============================================================

\section{Related Work}

\subsection{Electromagnetic parasitic extraction}

Ruehli's partial element equivalent circuit (PEEC) method represents
electromagnetic interactions between discretized conductors in circuit
form \cite{ruehli1974}. FastHenry accelerates three-dimensional
inductance extraction with a multipole algorithm \cite{kamon1994}.
Our R/L formulation belongs to this magnetoquasistatic partial-element
family.

Fie{\ss}er and Schwalbe automated parasitic extraction along critical
PCB paths with FastHenry2 and FasterCap \cite{fiesser2021}.
PowerSynth integrates parasitic extraction with power module layout
generation \cite{powersynth2019}. Its extraction methods include
hierarchical PEEC models, loop-based inductance extraction and
models that account for eddy currents \cite{le2019,le2021,le2023}.

\subsection{Projection-based model reduction}

Silveira et al.\ modeled frequency-dependent coupling inductances
in three-dimensional interconnects with reduced-order models
\cite{silveira1996}. PRIMA established a projection framework for
passive interconnect macromodeling \cite{prima1998}. Dou and Wu
studied direct mesh-based PEEC reduction \cite{dou2016}, and
Emiliani et al.\ derived Cauer ladder networks from PEEC eddy-current
formulations \cite{emiliani2026}. Our approach differs in the choice of inputs to model reduction. 
We construct the current-redistribution basis from
one assembled excitation per requested port,
avoiding a separate solve for each elementary
current channel.

\subsection{Terminal reduction and error estimation}

Many terminals can make conventional model reduction costly.
Li and Shi investigated frequency-dependent port packing
\cite{li2006}. Liu et al.\ exploited terminal relationships to
combine terminal and model order reduction \cite{liu2008}.
In our setting the boundary conditions specify how each port current
is distributed before the solve. They determine a transformation
that retains every requested port.

Feng and Benner \cite{feng2019} studied adaptive error estimation
for reduced linear systems. We exploit symmetry of the
resistance-weighted magnetic operator to bound errors in the
requested multiport matrices.

% ============================================================

\section{Multiport Electromagnetic Formulation}
% ============================================================

\subsection{Conductor discretization}

We discretize the conductors into $n$ rectangular elements
\cite{ruehli1974,kamon1994,hoer1965}. Element $i$ has length $\ell_i$,
width $w_i$, thickness $h_i$ and conductivity $\sigma_i$. Its
resistance is $r_i=\ell_i/(\sigma_i w_i h_i)$. We collect these
resistances in $D=\operatorname{diag}(r_1,\ldots,r_n)$.
Under reciprocal magnetoquasistatic conditions, the partial
inductance matrix $L_p\in\mathbb{R}^{n\times n}$ satisfies
$L_p=L_p\trans$. Removing one redundant potential per connected
component gives a reduced node-element incidence matrix
$A\in\mathbb{R}^{m\times n}$, assumed to have full row rank.

\subsection{Port excitation and contact boundary conditions}

Let $q$ denote the number of elementary current channels
in the discretized conductor model and $p$ the number
of requested R/L ports.
Each port is defined as a directed source-to-sink branch.
For a unit port excitation, we inject a total current
of $1~\mathrm{A}$ at the source terminal and withdraw
the same current at the sink terminal. We support two contact
boundary conditions.

\textbf{Equipotential contacts.}
All discretized nodes belonging to the same contact
are electrically connected and represented by a single
independent nodal potential.
The prescribed terminal current is applied to this
merged node.
The current distribution among the connected conductor
elements is determined by the network solution.

\textbf{Distributed current contacts.}
A uniform normal current density is prescribed over
the contact surface.
On a contact $\mathcal{C}$, each elementary region $k$ receives
a fraction $\alpha_k=a_k/\sum_{i\in\mathcal{C}}a_i$ of the
terminal current, proportional to its area $a_k$.
For perimeter-based contacts, the corresponding
intersection lengths replace the elementary areas.

Equipotential constraints are enforced by merging
the corresponding conductor nodes before constructing
the incidence matrix $A$.
Distributed current contacts are represented through
prescribed nodal injection weights.
Both contact models subsequently share the same
multiport electromagnetic formulation.
Let $B_s\in\mathbb{R}^{m\times q}$ denote the
elementary nodal excitation matrix and
$T\in\mathbb{R}^{q\times p}$ the transformation
that maps the requested port currents to the
elementary current channels.
The resulting nodal excitation matrix is
\begin{equation}
B=B_sT.
\label{eq:excitation}
\end{equation}

The $j$th column of $B$ represents the signed
nodal current injections associated with a unit
excitation of port $j$.
The transformation $T$ is constructed before the
electromagnetic solution and remains fixed for
each prescribed contact configuration.

\subsection{Equivalence of excitation composition}
\label{sec:equi}

Let $S(\omega)$ denote the linear nodal response
operator of the full-order discrete system.
The elementary current channels have impedance matrix
$Z_s=B_s\trans S B_s$.

For a fixed contact configuration, the prescribed
current transformation $T$ determines the requested
excitations through $B=B_sT$.
The corresponding voltage transformation is
$T\trans$, ensuring power consistency~\cite{kron1959}.
Consequently,
\begin{equation}
Z=B\trans S B=T\trans(B_s\trans S B_s)T=T\trans Z_sT.
\label{eq:congruence}
\end{equation}
This identity allows us to assemble the requested current
excitations before the full-order solve without introducing
any approximation in the port transformation.

We exploit this property
before constructing the reduced basis.
The initial excitation matrix contains only the
$p$ requested current directions, avoiding the
construction of the $q\times q$ elementary
impedance matrix while retaining all self and
mutual impedance terms of the requested ports.

\subsection{Full-order equations}

For conductor currents $J\in\mathbb{C}^{n\times p}$ and nodal
potentials $V\in\mathbb{C}^{m\times p}$, the magnetoquasistatic
equations with $p$ simultaneous right-hand sides are
\begin{equation}
(D+\jj\omega L_p)J=A\trans V,\qquad AJ=B.
\label{eq:fullfield}
\end{equation}
The requested impedance matrix is $Z=B\trans V$. For $\omega>0$,
its real part gives $R(\omega)$ and its imaginary part divided
by $\omega$ gives $L(\omega)$. We define $L(0)$ by the limit
of $L(\omega)$ as $\omega\to0^+$.

% ============================================================

\section{Proposed Reduction Method}
% ============================================================

\subsection{Exact discrete DC solution}

At DC, Eq.~\eqref{eq:fullfield} reduces to $DJ_0=A\trans V_0$
and $AJ_0=B$. After removing redundant nodal potentials,
we solve for $V_0$ using the conductance matrix
$G_d=AD^{-1}A\trans$. The resulting conductor currents are
\begin{equation}
J_0=D^{-1}A\trans G_d^{-1}B.
\label{eq:dcsolution}
\end{equation}
We use a sparse factorization of $G_d$ for all right-hand sides.
The DC port matrices are $R_0=J_0\trans DJ_0$ and
$L_0=J_0\trans L_pJ_0$.

For each excitation $b$, the corresponding column of $J_0$
minimizes $\tfrac12 i\trans Di$ subject to $Ai=b$ and thus
minimizes resistive loss for the prescribed nodal injections.
The DC solution retains the full conductor graph.
Only frequency-dependent current redistribution is
subsequently approximated.

\subsection{Resistance-weighted current projection}

Write $J(\omega)=J_0+\Delta J(\omega)$. Current conservation
requires $A\Delta J(\omega)=0$. Set $W=D^{-1/2}$ and define
the orthogonal projector
\begin{equation}
P=I-WA\trans G_d^{-1}AW.
\label{eq:projector}
\end{equation}

The projector is symmetric and idempotent. Since $AWP=0$,
every correction $\Delta J=WPy$ preserves the prescribed
nodal injections. The projected magnetic operator is
$H=PWL_pWP$. Combining Eqs.~\eqref{eq:excitation}
and~\eqref{eq:dcsolution} gives the projected excitation matrix
\begin{equation}
\begin{aligned}
F &= PWL_pJ_0\\
  &= PWL_pD^{-1}A\trans(AD^{-1}A\trans)^{-1}B_sT.
\end{aligned}
\label{eq:combined}
\end{equation}
The contact transformation $T$ thus enters before basis
construction. The matrix $F$ has $p$ columns, one per
requested port, regardless of the number $q$ of elementary
channels.

For $y$ in the range of $P$, the projected system
\mbox{$(I+\jj\omega H)y=-\jj\omega F$} gives the current response
\begin{equation}
J(\omega)=
J_0-\jj\omega W
(I+\jj\omega H)^{-1}F.
\label{eq:currentresponse}
\end{equation}

This formulation represents skin and proximity
effects through admissible redistribution of
conductor currents within the chosen discretization.

\subsection{Port impedance representation}

The DC equations and current conservation imply
$J_0\trans D\Delta J=V_0\trans A\Delta J=0$.
Since $AJ_0=B$, we can write $Z=B\trans V$ as
$Z=J_0\trans(D+\jj\omega L_p)J$.
Substituting Eq.~\eqref{eq:currentresponse} gives
\begin{equation}
Z(\omega)=
R_0+\jj\omega L_0+
\omega^2F\trans
(I+\jj\omega H)^{-1}F.
\label{eq:fullimpedance}
\end{equation}

The frequency-dependent portion of the requested
impedance is entirely represented by the projected
magnetic operator and the requested excitation
matrix, establishing a direct relationship between
excitation composition and current-space reduction.

\subsection{Shared Ritz approximation}

Choose a real orthonormal basis $Q\in\mathbb{R}^{n\times r}$
such that \mbox{$Q\trans Q=I$} and $PQ=Q$.
Projecting $H$ and $F$ onto this basis gives
\mbox{$H_r=Q\trans HQ$} and \mbox{$F_r=Q\trans F$}.
We approximate $(I+\jj\omega H)^{-1}F$ by the Ritz solution
\mbox{$\widehat Y(\omega)=Q(I+\jj\omega H_r)^{-1}F_r$}.
The reduced impedance matrix is
\begin{equation}
\widehat Z(\omega)=
R_0+\jj\omega L_0+
\omega^2F_r\trans
(I+\jj\omega H_r)^{-1}F_r.
\label{eq:reducedimpedance}
\end{equation}

The same basis is shared across requested branches
and sampled frequencies.
Projection-based frequency reuse is related to
earlier interconnect model reduction techniques
\cite{silveira1996,prima1998}.

The identities $PQ=Q$ and $AWP=0$ imply \mbox{$AWQ=0$}.
Thus the approximate current
\mbox{$\widehat J(\omega)=J_0-\jj\omega W\widehat Y(\omega)$}
preserves the terminal injections, \mbox{$A\widehat J(\omega)=B$}.

\subsection{Efficient multifrequency evaluation}

Since $H_r$ is real symmetric, we compute its eigendecomposition
$H_r=U\Lambda U\trans$ once and set $C_r=U\trans F_r$.
Let $c_k$ denote row $k$ of $C_r$ and $\lambda_k$ the
corresponding eigenvalue. Mode $k$ contributes
$\omega^2 c_k\trans c_k/(1+\jj\omega\lambda_k)$ to the
impedance in Eq.~\eqref{eq:reducedimpedance}. Separating the
real and imaginary parts gives
\begin{equation}
\begin{aligned}
\widehat R(\omega)&=R_0+
\sum_{k=1}^{r}\frac{\omega^2}{1+\omega^2\lambda_k^2}c_k\trans c_k,\\
\widehat L(\omega)&=L_0-
\sum_{k=1}^{r}\frac{\omega^2\lambda_k}{1+\omega^2\lambda_k^2}c_k\trans c_k.
\end{aligned}
\label{eq:modalRL}
\end{equation}

After constructing the reduced model, additional
frequency evaluations involve only reduced modal
quantities, and the same modal representation supplies both the
resistance and inductance matrices.

\subsection{Residual-based error bound}

Let $K(\omega)=I+\jj\omega H$ and define the residual
\mbox{$E(\omega)=F-K(\omega)\widehat Y(\omega)$}.
Galerkin orthogonality gives \mbox{$Q\trans E=0$}.

\begin{proposition}

For a real symmetric projected operator $H$ and a
real orthonormal Galerkin basis $Q$, the reduced
impedance error satisfies
\begin{equation}
\norm{Z-\widehat Z}_F
\leq
\omega^2\norm{E\herm E}_F.
\label{eq:errorbound}
\end{equation}

\end{proposition}

\begin{proof}

The columns of $\widehat Y$ lie in the range of $Q$, so
$\widehat Y\trans E=0$. Since $K$ is complex symmetric,
\begin{equation}
\begin{aligned}
Z-\widehat Z
&=\omega^2F\trans K^{-1}E\\
&=\omega^2(E+K\widehat Y)\trans K^{-1}E\\
&=\omega^2E\trans K^{-1}E
+\omega^2\widehat Y\trans E\\
&=\omega^2E\trans K^{-1}E.
\end{aligned}
\end{equation}
Since $H$ is real symmetric, the singular values of $K$
are $\sqrt{1+\omega^2\mu^2}$ for eigenvalues $\mu$ of $H$.
Hence $\norm{K^{-1}}_2\leq1$. The Schatten--H\"older
inequality \cite{bhatia1997} bounds $\norm{E\trans K^{-1}E}_F$
by $\norm{E}_{S_4}^2\norm{K^{-1}}_2$.
The identity $\norm{E}_{S_4}^2=\norm{E\herm E}_F$ completes
the proof.
\end{proof}

With $\eta(\omega)=\omega^2\norm{E\herm E}_F$,
Eq.~\eqref{eq:errorbound} gives
$\norm{R-\widehat R}_F\leq\eta$ and
$\omega\norm{L-\widehat L}_F\leq\eta$.
For $\omega>0$ and positive denominators, the reverse triangle
inequality yields the relative error bounds
\begin{equation}
\epsilon_R^{\mathrm{bound}}=
\frac{\eta}{\norm{\widehat R}_F-\eta},\quad
\epsilon_L^{\mathrm{bound}}=
\frac{\eta}{\omega\norm{\widehat L}_F-\eta}.
\label{eq:relativebounds}
\end{equation}
A nonpositive denominator is treated as an unsatisfied error
criterion. These bounds quantify the projection error of the
assembled discrete model.

\subsection{Efficient evaluation of the residual}

To avoid forming the full residual at every frequency, we
compute $F_{\perp}=F-QF_r$ and $H_{\perp}=HQ-QH_r$ once per
basis. With $U_r(\omega)=-\jj\omega(I+\jj\omega H_r)^{-1}F_r$,
the residual is $E(\omega)=F_{\perp}+H_{\perp}U_r(\omega)$.
We precompute the three Gram blocks $G_{FF}$, $G_{FH}$ and
$G_{HH}$ using $G_{XY}=X_{\perp}\trans Y_{\perp}$. This gives
\begin{align}
E\herm E
={}&G_{FF}
+G_{FH}U_r
+U_r\herm G_{FH}\trans
\nonumber\\
&+U_r\herm G_{HH}U_r.
\end{align}

The frequency-dependent error checks can therefore
be evaluated using matrices whose dimensions depend
on the requested branch count and the reduced
basis dimension.

\subsection{Adaptive basis enrichment}

The initial basis is constructed from dominant
directions of the projected excitation matrix $F$.
At each enrichment step, the reduced model is
evaluated over all requested positive frequencies.
Let $\Omega$ denote the set of positive angular
frequencies.

The frequency selected for enrichment is
\begin{equation}
\omega_*=
\underset{\omega\in\Omega}{\operatorname{argmax}}
\max\left(
\epsilon_R^{\mathrm{bound}}(\omega),
\epsilon_L^{\mathrm{bound}}(\omega)
\right).
\end{equation}

Real and imaginary residual directions associated
with this frequency are orthogonalized against the
existing basis.
Dominant independent directions are retained and
appended to $Q$.

Each step adds at most 16 modes, up to a total of 320.
We stop when both relative error bounds are at most 0.10
at every frequency in $\Omega$.

If the maximum basis dimension is reached without
satisfying the criterion, the result is
identified as lacking the requested internal bound.
The final number of modes depends on geometry, excitation space and
frequency range. 
\subsection{Magnetic interaction evaluation}

We evaluate self and near-field interactions using routines
derived from FastHenry \cite{fasthenrycode}.
For sufficiently separated elements, we use a second-order
approximation.

For two rectangular elements, let $\bm d$ denote the center
displacement, $d=\norm{\bm d}_2$ and $\Sigma$ the sum of the
two spatial covariance matrices.

The approximate mutual inductance is
\begin{align}
M_{ij}\approx{}&
\frac{\mu_0}{4\pi}
\frac{\bm\ell_i\trans\bm\ell_j}{d}
\nonumber\\
&\times
\left[
1+
\frac{
3\bm d\trans\Sigma\bm d
-d^2\operatorname{tr}(\Sigma)
}{2d^4}
\right].
\end{align}

The tested implementation uses a separation
parameter of 0.7.
This approximation reduces magnetic assembly cost.
Its error is assessed through numerical comparisons
separately from the projection residual bound.

% ============================================================

\section{Experiments}
% ============================================================

\subsection{Experimental setup}

Seven development configurations
from six PCB families are used to
develop the reduction algorithm and determine
a common set of numerical parameters, two held-out boards are reserved for independent
evaluation, as shown in
Table~\ref{tab:dimensions} .

\begin{table}[htbp]
\centering
\caption{Dimensions of the PCB R/L extraction problems.
$N_c$ denotes the number of planar copper cells,
$n$ the number of conductor elements,
$N_P$ the number of specified input ports,
$q$ the number of elementary current channels,
$p$ the number of requested directed branches,
and $r$ the final reduced basis dimension.}
\label{tab:dimensions}
\footnotesize
\setlength{\tabcolsep}{3pt}
\begin{tabular}{lrrrrrr}
\toprule
PCB & $N_c$ & $n$ & $N_P$ & $q$ & $p$ & $r$\\
\midrule
TPS5430       & 2323 & 5992  & 12  & 50  & 50  & 32\\
TPS43060      & 2900 & 5441  & 33  & 48  & 48  & 32\\
MPPT2420      & 4655 & 7358  & 24  & 34  & 34  & 64\\
SiC PFC       & 5423 & 7914  & 47  & 65  & 65  & 32\\
UC3842 D3     & 2053 & 3217  & 28  & 34  & 34  & 16\\
UC3842 Q2     & 2182 & 3425  & 36  & 43  & 43  & 16\\
DCDC\_LLC DC   & 5087 & 10468 & 113 & 179 & 151 & 0\\
DCDC\_LLC AC   & 8128 & 16649 & 113 & 511 & 151 & 64\\
\midrule
SC8703        & 3969 & 7077  & 55  & 695 & 53  & 32\\
DK065G        & 2613 & 4538  & 59  & 881 & 49  & 16\\
\bottomrule
\end{tabular}
\end{table}

The two UC3842 entries represent different rectifier
topologies (diode and synchronous rectification),
whereas the two DCDC\_LLC entries correspond to
different contact discretizations for DC and AC
extraction on the same board.
We time each board's full R/L sweep at 0, 1, 5, 10, 25, 50,
75 and 100~kHz.

For each $X\in\{R,L\}$, we divide the Frobenius norm of
$X_{\mathrm{ROM}}-X_{\mathrm{ref}}$ by that of $X_{\mathrm{ref}}$ at each
test frequency. We take the peak discrepancies $e_R^{\max}$ and
$e_L^{\max}$ independently over frequency. For nonzero reference
diagonal entries, we use absolute relative differences.
A signed branch vector $c$ gives the loop impedance $c\trans Zc$,
resistance $c\trans Rc$ and inductance $c\trans Lc$.

\subsection{FastHenry and jNO references}

Our principal R/L reference is the Linux FastHenry distribution
 \cite{kamon1994,silveira1996,fasthenrycode}. Both solvers receive
the same conductor netlist and signed terminal transformation.
The Arnoldi order was three except for MPPT2420 (six), LLC DC (one)
and LLC AC (four). The iterative tolerance was $10^{-6}$ for the
development boards and $10^{-3}$ for the held-out boards.

We also used the physics-based PEEC routines of jNO 0.4.1
 \cite{jno2026,jnocode} with
the JAX environment \cite{jax2018}. 
Our adapter converts the conductor
representation, applies each assembled port
excitation, and collects the corresponding
voltage responses column by column to construct
the full port impedance matrix.
We computed $L=\operatorname{Im}Z/\omega$ at positive frequencies
and used magnetic energy and mutual interactions at DC.
In a separate conductor test, the maximum relative impedance
discrepancy between the adapter and a native weighted excitation was
$3.285\times10^{-9}$ over the eight frequencies.
% ============================================================

\subsection{Experimental Results}
% ============================================================

Table~\ref{tab:runtime} and Table~\ref{tab:accuracy} reports the comparison on a shared Linux VM.

\begin{table}[htbp]
\centering
\caption{Time in seconds for extracting the complete R/L matrices at
eight frequencies on one shared Linux VM. FH denotes FastHenry
Arnoldi. The jNO time includes the multiport adapter.
The last two rows are held-out boards.}
\label{tab:runtime}
\footnotesize
\setlength{\tabcolsep}{3pt}
\begin{tabular*}{\columnwidth}{@{\extracolsep{\fill}}lrrrr@{}}
\toprule
PCB & Proposed & FH & jNO & $S_{\mathrm{FH}}$\\
\midrule
TPS5430 & 0.537 & 35.985 & 385.224 & 67.04\\
TPS43060 & 0.490 & 18.217 & 365.397 & 37.16\\
MPPT2420 & 0.909 & 21.523 & 563.784 & 23.69\\
SiC PFC & 0.960 & 16.595 & 736.862 & 17.29\\
UC3842 D3 & 0.186 & 2.517 & 124.378 & 13.52\\
UC3842 Q2 & 0.214 & 3.515 & 158.476 & 16.46\\
DCDC LLC & 6.908 & 1211.016 & 4273.995 & 175.31\\
\midrule
SC8703 & 0.778 & 689.452 & 743.465 & 886.36\\
DK065G & 0.340 & 691.198 & 465.873 & 2031.29\\
\bottomrule
\end{tabular*}
\par\smallskip
\begin{minipage}{\columnwidth}
\footnotesize
$S_{\mathrm{FH}}$ is the time ratio of FastHenry to the proposed method.
Here DCDC\_LLC reports the total time for both DC and AC extraction.
\end{minipage}
\end{table}

The measured workflow speedups include contributions
from contact treatment, numerical linear algebra,
magnetic interaction evaluation, model reduction
and implementation choices.

\begin{table}[htbp]
\centering
\caption{Maximum relative Frobenius discrepancies
(\%) across the eight frequencies. The last two
rows correspond to the held-out boards.}
\label{tab:accuracy}
\footnotesize
\setlength{\tabcolsep}{7pt}
\begin{tabular}{lrrrr}
\toprule
&
\multicolumn{2}{c}{FastHenry Arnoldi}
&
\multicolumn{2}{c}{Adapted jNO PEEC}\\

\cmidrule(lr){2-3}
\cmidrule(lr){4-5}

PCB & $R$ & $L$ & $R$ & $L$\\

\midrule
TPS5430    & 0.37 & 1.06 & 0.46 & 2.44\\
TPS43060   & 0.24 & 3.04 & 0.41 & 5.67\\
MPPT2420   & 0.32 & 1.22 & 0.47 & 2.82\\
SiC PFC    & 0.61 & 1.04 & 1.24 & 1.48\\
UC3842 D3  & 1.38 & 1.94 & 1.33 & 3.43\\
UC3842 Q2  & 2.16 & 2.12 & 2.10 & 3.84\\
DCDC LLC   & 2.19 & 3.08 & 2.07 & 6.15\\
\midrule
SC8703     & 0.40 & 3.94 & 0.37 & 5.96\\
DK065G     & 1.72 & 2.15 & 1.77 & 5.40\\
\bottomrule
\end{tabular}
\par\smallskip
\begin{minipage}{\columnwidth}
\footnotesize
The DCDC\_LLC results combine
separately verified DC and AC conditions.
\end{minipage}
\end{table}

\subsection{Generalization to DC-link capacitor busbars}

We tested the R/L solver without retuning on 136 bare busbars
connecting DC-link capacitors to a load (Table~\ref{tab:busbarcases}). These layouts, including
wide, slotted and split conductors, played no part in the
development or calibration of our method.  The PEEC reference
matrices describe the bare conductors at six frequencies from
0.2 to 1.2~MHz, all above the PCB test band.

\begin{table}[!htbp]
\centering
\caption{The 136 DC-link busbar layouts by nominal width.
Each layout was evaluated at six frequencies.}
\label{tab:busbarcases}
\footnotesize
\setlength{\tabcolsep}{2pt}
\begin{tabular*}{\columnwidth}{@{\extracolsep{\fill}}cccccc@{}}
\toprule
\multicolumn{2}{c}{Busbars} & \multicolumn{3}{c}{Ports per layout} & \\
\cmidrule(lr){1-2}\cmidrule(lr){3-5}
Width & Layouts & Capacitor & Load & Total &
\raisebox{0.75ex}[0pt][0pt]{\shortstack{Layout--frequency\\[1pt]pairs}}\\
\midrule
55~mm & 94 & 7 & 1 & 8 & 564\\
80~mm & 42 & 12 & 1 & 13 & 252\\
\bottomrule
\end{tabular*}
\end{table}

Internal checks triggered automatic fallback for 105 of the
136 layouts. The reduced basis failed the magnetic energy check
in 104 cases, the joint port and modal energy check failed in
one. The solver reverted to the last admissible smaller basis
and successfully recomputed all 105 responses.
After each fallback, the solver added no further modes and
returned the recomputed response as the final result for
that layout.

Across layouts, the median peak relative Frobenius discrepancy
was 3.53\% for $R$ and 0.70\% for $L$ (Table~\ref{tab:busbarresults}).
The $L$ discrepancy stayed below 0.89\% across all 816
layout--frequency pairs. For 128 of the 136 layouts (94.12\%),
both matrices were within 20\% of PEEC at every frequency.
For the remaining eight, only the $R$ discrepancy exceeded
20\%, and only at \mbox{0.8--1.2~MHz}.

With fallback costs included, the median speedup over PEEC
was $10.49\times$ across all 136 layouts.
Together, the tests on diverse power converter PCBs (DC to
100~kHz) and DC-link capacitor busbars (\mbox{0.2--1.2~MHz}) suggest
that the method can generalize across these substantially different
topologies and frequency ranges without retuning.

\begin{table}[!htbp]
\centering
\caption{Six-frequency sweep times and relative Frobenius
discrepancies from full-order PEEC for the 136 busbar layouts.}
\label{tab:busbarresults}
\footnotesize
\setlength{\tabcolsep}{3pt}
\begin{tabular*}{\columnwidth}{@{\extracolsep{\fill}}lrrr@{}}
\toprule
Group & Proposed (s) & PEEC (s) & Speedup\\
\midrule
55~mm & 4.49 & 42.94 & $9.65\times$\\
80~mm & 5.24 & 86.49 & $16.53\times$\\
All & 4.94 & 44.88 & $10.49\times$\\
\midrule
\end{tabular*}\par
\begin{tabular*}{\columnwidth}{@{\extracolsep{\fill}}lrrrr@{}}
& \multicolumn{2}{c}{$R$ discrepancy (\%)} &
  \multicolumn{2}{c}{$L$ discrepancy (\%)}\\
\cmidrule(lr){2-3}\cmidrule(lr){4-5}
$f$ (MHz) & Median & Max. & Median & Max.\\
\midrule
0.2 & 1.196 & 6.915 & 0.690 & 0.882\\
0.4 & 0.978 & 9.945 & 0.693 & 0.880\\
0.6 & 1.381 & 16.229 & 0.693 & 0.878\\
0.8 & 2.007 & 26.534 & 0.693 & 0.876\\
1.0 & 2.787 & 41.554 & 0.694 & 0.875\\
1.2 & 3.525 & 58.277 & 0.693 & 0.874\\
\midrule
Peak & 3.525 & 58.277 & 0.698 & 0.882\\
\bottomrule
\end{tabular*}
\par\smallskip
\begin{minipage}{\columnwidth}
\footnotesize
Times are medians for the full sweep. Speedup is the median
of the per-layout PEEC-to-proposed time ratios. Each frequency
row covers all 136 layouts. The peak row uses each layout's
maximum over frequency, separately for $R$ and $L$.
\end{minipage}
\end{table}

% ============================================================

\section{Ablation Studies}
\label{sec:ablation}

\subsection{Excitation composition before reduction}

We compare two ways of applying the same contact transformation.
Post-composition constructs responses for elementary
current channels and subsequently applies the
requested transformation.
Pre-composition constructs the requested current
excitations before model reduction(Section~\ref{sec:equi}).

Both workflows use the same conductor discretization,
magnetic operator, prescribed current weights and
set of $p$ requested ports.
The measured stages in Table~\ref{tab:ports} include excitation assembly,
the DC response, basis construction,
eigendecomposition, multifrequency recovery and
output transformation.

\begin{table}[htbp]
\centering
\caption{Effect of excitation composition on third-order
block Arnoldi reduction. The $q$ elementary current
channels describe the same $p$ requested ports in
both workflows.}
\label{tab:ports}
\footnotesize
\begin{tabular}{lrrrrr}
\toprule
PCB & Channels $q$ & Ports $p$ & Post (s) & Pre (s) & Ratio\\
\midrule
TPS43060 & 48  & 48 & 0.260  & 0.261 & 1.00\\
SC8703   & 695 & 53 & 11.864 & 0.433 & 27.40\\
DK065G   & 881 & 49 & 9.767  & 0.203 & 48.06\\

\bottomrule
\end{tabular}
\end{table}

TPS43060 has equal channel and port counts.
On SC8703 and DK065G, $q$ substantially exceeds $p$. Forming $B$
before reduction narrows the initial Arnoldi block and lowers the
cost of building the basis.

\subsection{Contact density and prescribed weights}

A group of elementary injection vectors $b_k$ with prescribed
weights $\alpha_k$ contributes
\begin{equation}
b_{\mathcal G}=\sum_{k\in\mathcal G}\alpha_k b_k.
\end{equation}
Any grouping that preserves this weighted sum leaves the requested
full-order excitation unchanged. We tested five grouping levels on
the same conductor mesh with the same branches and nodal injections.
For each pitch in Table~\ref{tab:grouping}, we grouped channels
within a square cell only if they shared the same layer, return
node and normalized injection pattern.

\begin{table}[!htbp]
\centering
\caption{Effect of contact grouping on channel count $q$ and
speedup from pre-composition. TPS43060 has 48 channels at
every grouping pitch.}
\label{tab:grouping}
\footnotesize
\setlength{\tabcolsep}{2pt}
\begin{tabular*}{\columnwidth}{@{\extracolsep{\fill}}lrrrrr@{}}
\toprule
& TPS43060 & \multicolumn{2}{c}{SC8703} & \multicolumn{2}{c}{DK065G}\\
\cmidrule(lr){2-2}\cmidrule(lr){3-4}\cmidrule(lr){5-6}
Pitch (mm) & Speedup & $q$ & Speedup & $q$ & Speedup\\
\midrule
8 & $1.00\times$ & 98 & $1.97\times$ & 100 & $2.05\times$\\
4 & $0.98\times$ & 113 & $2.29\times$ & 123 & $2.84\times$\\
2 & $1.01\times$ & 173 & $3.65\times$ & 209 & $5.28\times$\\
1 & $1.01\times$ & 343 & $9.17\times$ & 457 & $18.33\times$\\
0.5 & $1.03\times$ & 695 & $27.96\times$ & 881 & $52.26\times$\\
\bottomrule
\end{tabular*}
\par\smallskip
\begin{minipage}{\columnwidth}
\footnotesize
We timed the same stages as in Table~\ref{tab:ports}. Speedup is the ratio of median times
(post/pre) over three interleaved runs per method.
\end{minipage}
\end{table}

\subsection{Batched solution and frequency reuse}

A further experiment evaluates four computational
strategies on the same discrete equations.

\begin{description}

\item[A]
Full-order current redistribution solved independently
for each branch and frequency.

\item[B]
Full-order current redistribution using batched
independent iterative recurrences.

\item[C]
A shared fixed-dimensional basis containing at
most 32 modes.

\item[D]
The proposed adaptive shared-basis formulation.

\end{description}

An additional configuration, denoted by
$C_{\mathrm{sep}}$, reconstructs the fixed basis
at each positive frequency.

For A and B, the iterative residual target is $10^{-8}$. The
full-order reference can be computed by solving
\begin{equation}
(I+\omega^2H^2)X=F,
\end{equation}
followed by
\begin{align}
R=R_0+\omega^2F\trans X,\quad 
L=L_0-\omega^2F\trans HX.
\end{align}

The batched implementation combines independent
iterative operations into matrix operations,
allowing more efficient evaluation of the common
magnetic operator.
Strategies C and D introduce current-space
reduction, and the comparison between $C_{\mathrm{sep}}$ and C
isolates the effect of sharing the reduced basis
across positive frequencies.

\begin{table}[htbp]
\centering
\caption{Time ratios from the controlled
computational ablation experiment.
Each entry divides the time of the numerator
by that of the denominator. Only the column
marked AC is restricted to the AC stage.}
\label{tab:ablation}
\footnotesize
\setlength{\tabcolsep}{4pt}
\begin{tabular}{lrrrrr}
\toprule
PCB
& A/B
& $(C_{\mathrm{sep}}/C)_{\mathrm{AC}}$
& $C_{\mathrm{sep}}/C$
& C/D
& A/D\\
\midrule

TPS5430
& 5.11 & 6.94 & 1.85 & 0.93 & 128.25\\

TPS43060
& 6.49 & 6.89 & 1.87 & 0.93 & 258.55\\

MPPT2420
& 4.66 & 6.89 & 1.70 & 0.81 & 221.86\\

SiC PFC
& 5.26 & 6.98 & 1.84 & 0.93 & 229.98\\

UC3842 D3
& 5.26 & 6.70 & 1.81 & 1.06 & 73.91\\

UC3842 Q2
& 5.09 & 6.50 & 1.75 & 1.06 & 85.75\\

\bottomrule
\end{tabular}
\end{table}

The ratios in Table~\ref{tab:ablation} are computed
from three-run median times, and apart from the AC-only column, the measurements
cover prepared netlist input through matrix export.

Batching sped up the full-order calculations by factors of
4.66--6.49. Sharing the fixed basis across the seven positive
frequencies sped up the AC stage by factors of 6.50--6.98
and the complete workflow by factors of 1.70--1.87.

\subsection{Adaptive basis accuracy}

\begin{table}[htbp]
\centering
\caption{Adaptive model discrepancy from the
full-order discrete reference A.}
\label{tab:adaptive}
\footnotesize
\begin{tabular}{lrrr}
\toprule
PCB & Modes & $R$ (\%) & $L$ (\%)\\
\midrule
TPS5430   & 32 & 0.462 & 0.793\\
TPS43060  & 32 & 0.444 & 1.139\\
MPPT2420  & 64 & 0.269 & 0.887\\
SiC PFC   & 32 & 1.253 & 0.430\\
UC3842 D3 & 16 & 1.290 & 0.731\\
UC3842 Q2 & 16 & 2.076 & 1.122\\
\bottomrule
\end{tabular}
\end{table}

For MPPT2420 with a fixed 32-mode basis, the residual-based
relative error bounds in Eq.~\eqref{eq:relativebounds} exceeded
10\% for both $R$ and $L$ at 75 and 100~kHz. With 64
adaptive modes the maximum observed resistance discrepancy fell from
7.187\% to 0.269\%, and the inductance discrepancy fell from 1.561\%
to 0.887\%. Both UC3842 configurations required only 16 modes.

Adaptation allocates modes according to problem difficulty but adds
the cost of residual evaluation and basis enrichment. Its timing
relative to a fixed basis therefore depends on the retained dimension
and the difficulty of extraction. 

% ============================================================

\section{Limitations and Future Work}
% ============================================================

Our method has achieved fast extraction speeds while maintaining accuracy.However, small relative Frobenius discrepancies can coexist
with large local errors in individual branches,
weak mutual couplings, and application-specific
electrical quantities.

We plan to extend the framework with a fast model for
extracting the capacitance ($C$) and conductance ($G$)
matrices. We will then validate the full extraction
workflow against measurements on power converter
PCB prototypes and apply this method to the design automation of
 these PCBs.

% ============================================================

\section{Conclusion}

We present a framework for extracting multiport
parasitics on power converter PCBs.
For R/L extraction, we assemble the requested
port excitations before model reduction and
retain all requested ports and mutual couplings.
An exact discrete DC solution, a resistance-weighted
projection, and a shared adaptive Ritz basis
yield the frequency response with a computable
matrix error bound for the projected discrete system.

Across nine configurations and eight frequencies, maximum R/L
matrix discrepancies were 2.19\% and 3.94\% relative to FastHenry
Arnoldi and 2.10\% and 6.15\% relative to the adapted jNO PEEC
workflow. On a shared Linux VM, extraction took less than one
second on eight of nine configurations, including both held-out
boards. The FastHenry-to-proposed time ratio on the seven
development configurations was 13.52--175.31 (median 23.69).
The single-run ratios were 886.36 on SC8703 and 2031.29 on DK065G.

Without retuning, the solver kept the inductance discrepancy below
0.89\% on all 136 DC-link capacitor busbars. Resistance discrepancies exceeded 20\% on
eight layouts. The median paired speedup over full-order
PEEC was $10.49\times$.

Future work will focus on developing a fast C/G extraction
model and validating the complete framework on power
converter PCB prototypes.

\medskip
\noindent\begin{minipage}{\linewidth}
\small

\textbf{Use of AI tools.}
The authors used OpenAI ChatGPT to assist with manuscript preparation. The authors
take full responsibility for the content, results, interpretation
and references.
\end{minipage}

\begingroup
\small
\raggedright
% BibTeX numbers references in order of first citation.
\AddToHook{cmd/thebibliography/after}{%
  \setlength{\itemsep}{3pt plus 1pt minus 1pt}%
  \setlength{\parsep}{0pt}%
}
\bibliographystyle{unsrt}
\bibliography{rlextraction}
\endgroup

\end{document}